%% file: main.tex
\documentclass[runningheads]{llncs}
\usepackage[T1]{fontenc}
\usepackage{booktabs}
\usepackage{xltabular}
\usepackage{amsmath,amssymb}
\usepackage{algorithm}  
\usepackage{algpseudocode}
\usepackage{hyperref}
\usepackage{graphicx}
\usepackage{wrapfig}
\usepackage{needspace}
\usepackage{multirow}
\usepackage{enumitem}
\usepackage{xspace}
\usepackage{pifont}
\AddToHook{env/equation/begin}{%
  \setlength{\abovedisplayskip}{4pt plus 1pt minus 1pt}%
  \setlength{\belowdisplayskip}{\abovedisplayskip}%
  \setlength{\abovedisplayshortskip}{0pt plus 1pt}%
  \setlength{\belowdisplayshortskip}{3pt plus 1pt minus 1pt}%
}
\DeclareRobustCommand{\method}{DRAFT\xspace}
\DeclareRobustCommand{\methodexact}{DRAFT\nobreakdash-exact\xspace}
\begin{document}
\title{DRAFT: Recursive Self-Improvement in Sequential Recommendation via Distribution-Aware Score Adjustment and Rademacher-Sampled Fidelity Testing}

\titlerunning{RSI in Sequential Recommendation via DRAFT}

\author{Yunje Kang\inst{1}\and
Zae Myung Kim\inst{2} \and
Hyunji Jeong\inst{3}$^{\star}$  \and
Kwanghee Lee\inst{1}\thanks{Corresponding authors.}}
\authorrunning{Y. Kang et al.}
\institute{Kumoh National Institute of Technology, South Korea \email{\{k1robot,kwanghee\}@kumoh.ac.kr} \and
University of Minnesota, USA
\email{kim01756@umn.edu} \and
Kongju National University, South Korea
\email{hjjeong@kongju.ac.kr}}
\maketitle
\input{sections/00_abstract}
\input{sections/01_introduction}
\input{sections/02_related_work}
\input{sections/03_rsir_investigation}
\input{sections/04_methodology}
\input{sections/05_experiments}
\input{sections/06_conclusion}

\subsubsection{Use of Generative AI.}
Generative AI tools were used to refine grammar and improve the readability of author-written text, as well as to automate experimental workflows, result collection, and the generation of tables and figures.

\bibliographystyle{splncs04}
\bibliography{ref}
\end{document}

%% file: sections/00_abstract.tex
\begin{abstract}
Sequential recommenders can improve recursively by generating synthetic sequences and retraining on them.
To prevent errors from accumulating, Recursive Self-Improving Recommendation (RSIR) checks whether each generated sequence still predicts the user's real interactions.
Even when individual sequences pass this test, popular items can account for a growing share of the synthetic data over successive iterations, eventually reducing recommendation accuracy. 
We introduce \method (Distribution-Aware Score Adjustment and Rademacher-Sampled Fidelity Testing), which curbs this concentration by penalizing items generated more frequently than their share in the current training data.
To reduce generation cost, \method tests sequences in batches and estimates item ranks from a uniform sample of items, using a Rademacher error bound to determine the sample size.
We also evaluate \methodexact, which computes ranks over the full item catalog. Neither variant requires an additional model.
Across three datasets and three backbone models, \methodexact outperforms RSIR in all 18 comparisons, improving NDCG@20 by up to 4.3\%.
\method also improves NDCG@20 over RSIR while achieving up to a $7.8\times$ speedup in generation. Code and data are available at: \url{https://github.com/gangyj071/DRAFT}
\keywords{Sequential Recommendation  \and Data augmentation \and Recursive self-improvement.}
\end{abstract}

%% file: sections/01_introduction.tex
\section{Introduction}\label{sec:intro}

Sequential recommendation, which aims to predict a user's next item from their historical behaviors, is central to online services such as e-commerce, media streaming, and news feeds.
A central challenge in sequential recommendation is data sparsity: users interact with few items, leaving short sequences and sparse transition signals.
To alleviate this, various data augmentation methods have been explored~\cite{dang2024survey}. Early methods apply heuristic transformations to the observed sequences, such as cropping, masking, or reordering their interactions~\cite{xie2022cl4srec}. More recent methods use an auxiliary model, e.g., a diffusion model, to generate novel yet plausible sequences~\cite{liu2023diffuasr,yin2024dr4sr}. However, the former can only recombine interactions already present in the original data, and the latter requires training and maintaining an additional model.

In contrast, Zhang et al.~\cite{rsir} proposed Recursive Self-Improving Recommendation (RSIR), where the recommender generates synthetic sequences and recursively retrains on them without an external model. Because uncontrolled use of self-generated data severely degrades performance~\cite{shumailov2024ai}, it screens every generated sequence with a \textbf{fidelity test}: the sequence is kept only if, given the sequence as context, the model still ranks at least one of the user's remaining real items within the top $\tau$. This test keeps the synthetic sequences close to the original data. RSIR reports consistent gains across datasets and backbones, and our experiments confirm the single-iteration gains (Sect.~\ref{sec:overall}).

\begin{figure}[t]
  \centering
  \includegraphics[width=\textwidth]{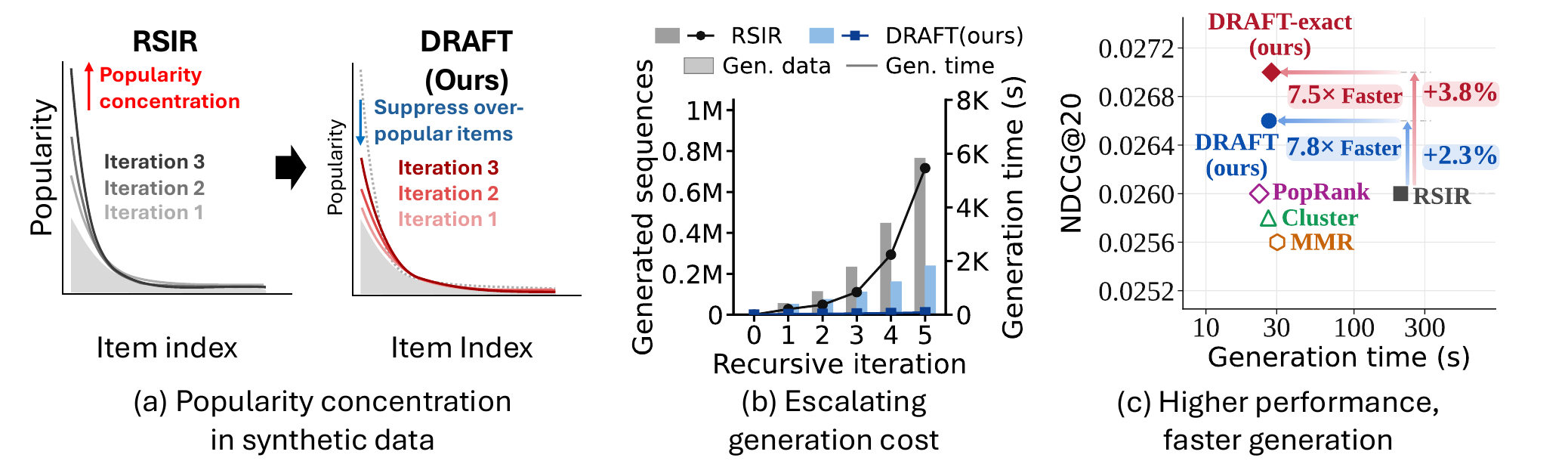}
  \caption{(a) Under RSIR, popular items account for a growing share of synthetic interactions over successive iterations. (b) The number of sequences RSIR generates grows rapidly, driving up generation time. (c) Compared with RSIR, \method improves NDCG@20 by 2.3\% with a $7.8\times$ generation speedup, and \methodexact improves NDCG@20 by 3.8\% with a $7.5\times$ speedup.}
  \label{fig:intro}
  \vspace{-5mm}
\end{figure}

However, we find that RSIR has two serious issues. First, RSIR suffers from \textbf{popularity concentration}: the share of popular items in the synthetic sequences grows over recursive iterations (Fig.~\ref{fig:intro}(a)). Because popular items appear frequently in the training data, the model generates them more often than other items, and since the synthetic sequences are added to the training data of the next iteration, the effect compounds. RSIR's fidelity test cannot prevent this, as it verifies each generated sequence on its own \textit{without regard to the item distribution}. Although individually close to the original data, these sequences collectively shift the popularity distribution.
Consequently, RSIR's NDCG@20 declines over iterations, eventually falling below the unaugmented backbone (Fig.~\ref{fig:ri_eval}).
The second issue is \textbf{computational cost}. To test the fidelity of a candidate sequence, RSIR ranks all items, so the cost of the test grows with both the number of items and the number of candidate sequences. Moreover, candidate sequences are drawn from the current dataset, which grows \textbf{exponentially} as synthetic sequences are added (Fig.~\ref{fig:intro}(b)), making the test increasingly expensive in later iterations.

To address both issues, we propose \textbf{\method} (Distribution-Aware Score Adjustment and Rademacher-Sampled Fidelity Testing). \method keeps RSIR's rule of rejecting synthetic sequences that leave the original data space. In addition, it penalizes an item whenever its frequency among the generated items exceeds its frequency in the current training data, so that the synthetic sequences do not distort the item popularity distribution.
To make the test efficient, \method does not rank the target item against all $|\mathcal{V}|$ items. Instead, it builds on a simple observation: being in the top $\tau$ means that at most a fraction $\tau/|\mathcal{V}|$ of the items score at least as high as the target, and this fraction can be estimated from a random sample. (We call the variant that ranks all items instead of a sample \methodexact.) The estimation error is bounded with Rademacher averages, following ABRA~\cite{abra}, which give a tighter, data-dependent bound than distribution-free bounds such as Hoeffding's inequality. Finally, \method evaluates the test across a batch of sequences, leaving decisions unchanged while removing per-sequence overhead and driving most of the speedup.

Our contributions are as follows.
\begin{itemize}[nosep]
\item \textbf{Analysis.} We show that RSIR's fidelity test lets popular items concentrate in the synthetic data over iterations, explain why, and show that this concentration eventually drives accuracy below the backbone.
\item \textbf{Distribution-aware score adjustment.} We penalize items generated beyond their share in current training data, keeping the synthesis close to the training distribution.
\item \textbf{Rademacher-sampled fidelity testing.} We estimate test ranks from a uniform item sample using a Rademacher bound, automatically cap the sample size at the catalog size, and evaluate tests across batches.
\item \textbf{Results.} Across three datasets and three backbones, \methodexact outperforms RSIR in all 18 settings, improving NDCG@20 by 2.6--4.3\% with SASRec, and \method reduces generation time by 6.2--7.8$\times$ while remaining more accurate than RSIR (Fig.~\ref{fig:intro}(c)).
\end{itemize}

%% file: sections/02_related_work.tex
\vspace{-3mm}
\section{Related Work}
\vspace{-2mm}
\subsubsection{Data Augmentation for Sequential Recommendation.}
Data augmentation addresses sparsity by modifying the training data~\cite{dang2024survey}. Existing methods either transform observed sequences with operations such as cropping, masking, and reordering~\cite{xie2022cl4srec}, or generate new sequences with a separate model, such as a diffusion model~\cite{liu2023diffuasr} or a dataset regenerator~\cite{yin2024dr4sr}. \method uses the recommender itself to generate synthetic sequences.

\vspace{-3mm}
\subsubsection{Self-Improvement on Self-Generated Data.}
Models can lose diversity when repeatedly trained on their own outputs~\cite{shumailov2024ai}. Keeping real data alongside synthetic data can mitigate collapse~\cite{gerstgrasser2024collapse}. In recommendation, feedback from earlier recommendations can amplify popularity bias~\cite{chaney2018algorithmic,klimashevskaia2024survey,mansoury2020feedback}. RSIR uses a pointwise fidelity test to screen synthetic sequences~\cite{rsir}. DA-RSIR selects sequences for retraining from among those that pass~\cite{da-rsir}. \method addresses popularity concentration by penalizing items generated beyond their training share and estimates the ranks used in the fidelity test.

\vspace{-3mm}
\subsubsection{Sampling with Error Guarantees.}
Krichene and Rendle~\cite{krichene2020sampled} showed that naively sampled evaluation metrics can disagree with their full-catalog counterparts. Our fidelity test estimates a normalized rank and uses an error bound to choose the sample size. Hoeffding's inequality~\cite{hoeffding} gives a distribution-free bound. Rademacher averages yield data-dependent bounds~\cite{bartlett2002rademacher} and can guide progressive sampling~\cite{riondato2015mining}. \method adopts the Rademacher bound of ABRA~\cite{abra} and adapts its sample-size schedule so the sample never exceeds the finite item set.

%% file: sections/03_rsir_investigation.tex
\vspace{-3mm}
\section{RSIR~\cite{rsir} and Its Issues}

\vspace{-1mm}
\subsection{Background: Recursive Self-Improving Recommendation (RSIR)}
Let $\mathcal{U}$ be the set of users and $\mathcal{V}$ the set of items.
Each user $u \in \mathcal{U}$ has an item sequence $S_u = (v_1, \ldots, v_T)$ over $\mathcal{V}$.
The initial dataset $\mathcal{D}_0 = \{S_u \mid u \in \mathcal{U}\}$ contains no synthetic data.
The RSIR framework is an iterative self-improvement loop.
Each iteration $k \ge 0$ consists of the following four steps.

\begin{enumerate}
  \item \textbf{Model training.}
 A recommendation model $f_k$ is trained on the current dataset $\mathcal{D}_k$, where $f_k(v \mid S)$ denotes the score of item $v$ as the next item after sequence $S$.
 
  \item \textbf{Candidate sequence generation.}
Given a sequence $S_u \in \mathcal{D}_k$, the method constructs a contiguous subsequence of random length $t<T$ as the context sequence $S_{\mathrm{ctx}} = (v_1, \ldots, v_t)$.
It then appends a generated item $v_{\mathrm{gen}}$ to form the candidate sequence $S'_{\mathrm{ctx}} = (v_1, \ldots, v_t, v_{\mathrm{gen}})$.
Following the authors' official implementation, the generated item is the one that the model $f_k$ scores \emph{highest} given the context:
\begin{equation}
    v_{\mathrm{gen}} = \arg\max_{v} f_k(v \mid S_{\mathrm{ctx}}),
    \label{eq:vgen}
\end{equation}
where $v$ ranges over the items in $S_u$ with probability $\rho$ and over the full item set $\mathcal{V}$ with probability $1-\rho$.

  \item \textbf{Fidelity test.}
  The model $f_k$ ranks all items given $S'_{\mathrm{ctx}}$.
  The candidate passes if at least one remaining item in $S_u \setminus S'_{\mathrm{ctx}}$ ranks within the top $\tau$:
  \begin{equation}
    \exists\, v \in S_u \setminus S'_{\mathrm{ctx}} \quad \text{such that} \quad \mathrm{Rank}_{f_k}(v \mid S'_{\mathrm{ctx}}) \le \tau,
    \label{eq:fidelity}
  \end{equation}
  where $\mathrm{Rank}_{f_k}(v \mid S'_{\mathrm{ctx}})$ is the rank $f_k$ assigns to $v$ given $S'_{\mathrm{ctx}}$.
  The test keeps each synthetic sequence close to the user's preference manifold.

  \item \textbf{Dataset update.}
  Candidates that pass the fidelity test are added to $\mathcal{D}_k$, giving the next dataset $\mathcal{D}_{k+1}$.
\end{enumerate}
The loop then repeats with $\mathcal{D}_{k+1}$.

\vspace{-2mm}
\subsection{Issues with RSIR}
\vspace{-1mm}

\subsubsection{Popularity Concentration.}
Popular items appear in many item sequences, so the appended item $v_{\mathrm{gen}}$, drawn from $S_u$ with probability $\rho$, is often popular. Candidates extended with popular items also pass the fidelity test more easily than those extended with rare items: a popular item co-occurs with a wide range of other items, so appending it moves a candidate only slightly away from the user's preference manifold, and $f_k$ is still likely to rank a held-out item within the top $\tau$. Neither Eq.~\eqref{eq:vgen} nor Eq.~\eqref{eq:fidelity} counteracts this bias.

\subsubsection{Computational Cost.}
The two main steps, the candidate sequence generation and the fidelity test, rank all items for every sequence, which costs $O(|\mathcal{D}_k||\mathcal{V}|)$ at iteration $k$. We omit the inference cost of $f_k$ for simplicity. 
Let $M_k$ be the number of synthetic sequences added at iteration $k$. In our experiments, $M_k$ roughly doubles at each iteration, i.e., $M_k \approx 2^k M_0$, so $|\mathcal{D}_k| \approx |\mathcal{D}_0| + (2^k-1)M_0$. The cost is therefore $O\bigl((|\mathcal{D}_0| + 2^k M_0)|\mathcal{V}|\bigr)$, \textbf{growing exponentially in $k$}. The training time of $f_k$ also grows with $|\mathcal{D}_k|$.

%% file: sections/04_methodology.tex
\vspace{-2mm}
\section{Methodology}
\begin{figure}[h]
  \centering
  \includegraphics[width=0.9\linewidth]{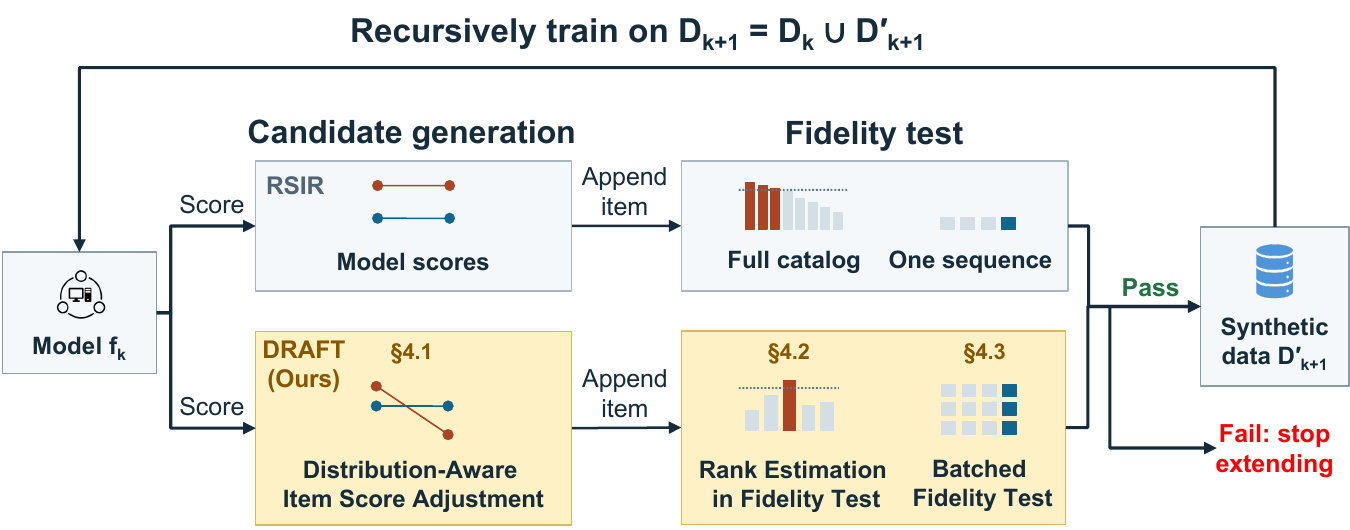}
  \caption{Overview of \method. The recommender penalizes \textbf{over-generated} items before extending a sequence, then tests candidate extensions \textbf{in batches} using a \textbf{uniform item sample}. Passing extensions provide synthetic data for the next training cycle.}
  \label{fig:method}
  \vspace{-5mm}
\end{figure}

\vspace{-2mm}
We introduce \method to address the two aforementioned issues (Fig.~\ref{fig:method}).
\vspace{-3mm}

\vspace{-3mm}
\subsection{Distribution-Aware Score Adjustment}
\label{sec:penalty}

We reduce popularity concentration by penalizing over-generated candidates.
\vspace{-5mm}

\subsubsection{Popularity Distributions.}
At iteration $k$, let $n_k(v)$ and $n_k^{\text{syn}}(v)$ be the number of times item $v$ appears in the current dataset $\mathcal{D}_k$ and in the synthetic sequences generated at iteration $k$, respectively. The corresponding popularity distributions are
\begin{equation}
  \pi_k(v) = \frac{n_k(v)}{\sum_{v' \in \mathcal{V}} n_k(v')}
  \quad \text{and} \quad
  \pi_k^{\text{syn}}(v) = \frac{n_k^{\text{syn}}(v)}{\sum_{v' \in \mathcal{V}} n_k^{\text{syn}}(v')}.
\end{equation}
We call item $v$ \emph{over-generated} if $\pi_k^{\text{syn}}(v) > \pi_k(v)$.
\vspace{-5mm}
\subsubsection{Score Adjustment.}
\begin{figure}[t]
  \centering
  \begin{tabular}{@{}c@{\hspace{0.04\linewidth}}c@{}}
    \includegraphics[height=0.255\linewidth]{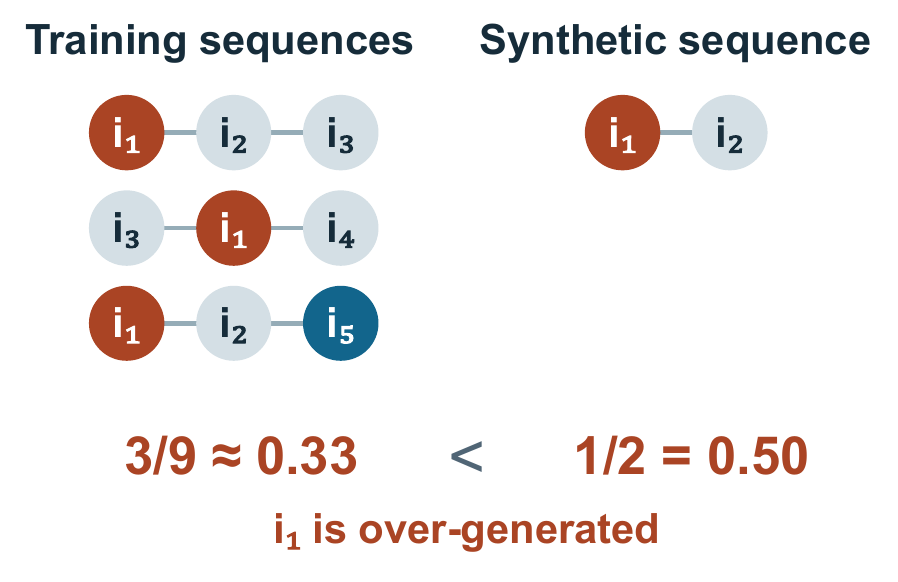} &
    \includegraphics[height=0.255\linewidth]{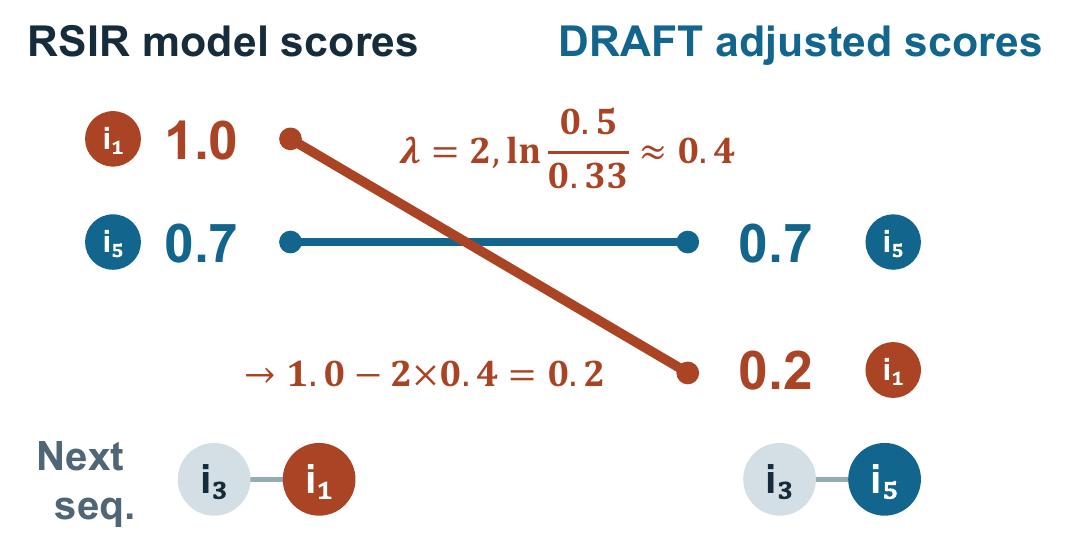} \\[2pt]
    \small (a) Over-generation of $i_1$ &
    \small (b) Next-item choice after $i_3$
  \end{tabular}
  \caption{Distribution-aware score adjustment (Sect.~\ref{sec:penalty}).}
  \label{fig:m}
  \vspace{-3mm}
\end{figure}

Given $f_k$'s score $y_v = f_k(v, S_{\mathrm{ctx}})$ for item $v$ after $S_{\mathrm{ctx}}$, we define the adjusted score as
\begin{equation}
  \tilde{y}_v = y_v - \lambda \cdot \max\!\left(0,\ \ln \frac{\pi_k^{\text{syn}}(v)}{\pi_k(v)}\right),
  \label{eq:adjustment}
\end{equation}
where $\lambda > 0$ controls the strength of the adjustment. Only over-generated items have a positive log-ratio, so only their scores are reduced; all other items, including popular ones, keep their original scores. 
We then pick the generated item $v_{\text{gen}}$ in Eq.~\eqref{eq:vgen} from $\tilde{y}_v$ instead of $y_v$, which pushes the next popularity distribution $\pi_{k+1}$ close to $\pi_k$.
In Fig.~\ref{fig:m}, the penalty on $i_1$ renders $i_5$ the highest-scoring item after $i_3$.

\subsection{Rademacher-Sampled Fidelity Testing}
\label{sec:estimation}
\vspace{-2mm}
We estimate item ranks from a uniform sample and use a bound based on Rademacher averages to decide when the sample is large enough. When $L < |\mathcal{V}|$ items suffice, the fidelity test scores only those $L$ items.
This reduces the time complexity from $O(|\mathcal{D}_k||\mathcal{V}|)$ to $O(|\mathcal{D}_k|L)$.

\vspace{-2mm}
\subsubsection{Sampled Fidelity Test.}
\vspace{-2mm}

\begin{figure}[ht]
  \centering
  \begin{tabular}{@{}c@{\hspace{0.025\linewidth}}c@{}}
    \includegraphics[height=0.306\linewidth]{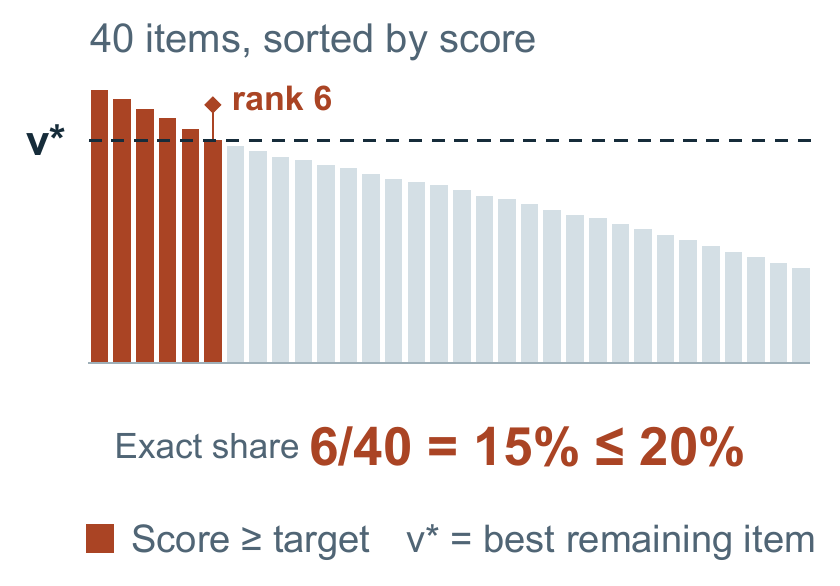} &
    \includegraphics[height=0.306\linewidth]{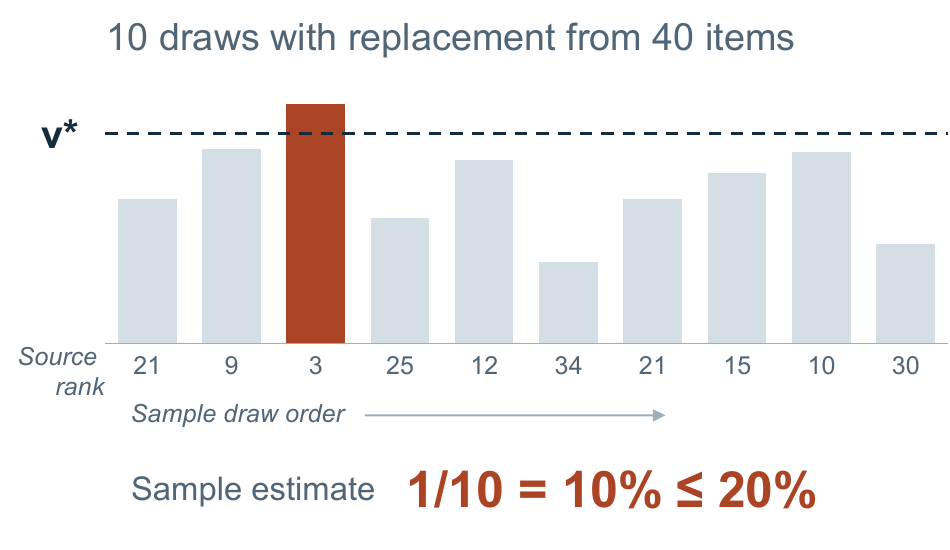} \\[2pt]
    \small (a) Exact rank over 40 items &
    \small (b) Rank estimate from 10 draws
  \end{tabular}
  \caption{Exact and sampled fidelity tests for the same candidate sequence. In (b), \method samples until $\Delta \le \varepsilon$, ensuring that all normalized rank estimates are within $\varepsilon$ of their exact values with probability at least $1-\delta$.
}
  \label{fig:sampled-test}
  \vspace{-5mm}
\end{figure}

The exact test in Eq.~\eqref{eq:fidelity} checks whether the highest-scoring remaining item $v^* \in S_u \setminus S'_{\mathrm{ctx}}$ ranks within the top~$\tau$ of $\mathcal{V}$, i.e., whether its normalized rank $p_u = \mathrm{Rank}_{f_k}(v^* \mid S'_{\mathrm{ctx}}) / |\mathcal{V}|$ satisfies $p_u \le \tau/|\mathcal{V}|$.
The sampled test estimates $p_u$ from $L$ items $v_1, \dots, v_L$ drawn from $\mathcal{V}$ uniformly at random with replacement.
A sequence passes if
\begin{equation}
  \hat{p}_u = \frac{1}{L}\sum_{l=1}^{L} \mathbf{1}\bigl[ y_{v_l} \ge y_{v^*} \bigr] \;\le\; \frac{\tau}{|\mathcal{V}|},
  \label{eq:sampled-check}
\end{equation}
where $\mathbf{1}[\cdot]$ equals $1$ if the condition holds and $0$ otherwise.
Both tests accept the candidate in Fig.~\ref{fig:sampled-test} at the same $20\%$ cutoff.

The sampled ranking is reused for candidate sequence generation at the next iteration.
Because $v_{\mathrm{gen}}$ is then chosen from only $L$ items, an appropriate next item is found less often, so $\mathcal{D}_k$ becomes \textbf{smaller} in practice.

\subsubsection{Uniform Error Bound via Rademacher Averages and Incremental Sampling.}

The sampled test is reliable only if $\hat{p}_u$ is close to $p_u$ for all sequences simultaneously, i.e., $\sup_u |\hat{p}_u - p_u| < \varepsilon$ with probability at least $1-\delta$. Since $p_u$ is \textbf{unknown} unless all items are drawn, we bound this error using Rademacher averages. We use the same $L$ sampled items for all sequences and represent each $S_u$ by a vector $\mathbf{x}_u \in \{0,1\}^L$ whose $i$-th entry is $\mathbf{1}[y_{v_i} \ge y_{v^*}]$. The uniform bound of ABRA~\cite{abra}, originally stated for graphs, also applies to these vectors: with probability at least $1-\delta$,
\begin{equation}
\sup_{u} |\hat{p}_u - p_u| \le \Delta(\omega^*, L, \delta)
:= \frac{\bigl( \sqrt{\ln(2/\delta)} + \sqrt{\ln(2/\delta) + 2L\omega^*} \bigr)^2}{2L} + \sqrt{\frac{\ln(2/\delta)}{2L}},
\label{eq:delta}
\end{equation}
where $\mathcal{W}$ is the set of distinct vectors $\mathbf{x}_u$ and
\begin{equation}
\omega^* = \min_{r > 0} \frac{1}{r} \ln \sum_{\mathbf{x} \in \mathcal{W}} \exp\Bigl( \frac{r^2 \lVert \mathbf{x} \rVert^2}{2L^2} \Bigr)
\label{eq:omega}
\end{equation}
upper-bounds the empirical Rademacher average of the sample.

Since the required sample size is unknown in advance, we enlarge the sample over rounds. At round $i$, we extend the sample to $L_i$ items, compute $\omega^*_i$ by Eq.~\eqref{eq:omega}, and stop once $\Delta(\omega^*_i, L_i, \delta/2^i) \le \varepsilon$. Because $\omega^* \ge 0$, we set $L_1$ to the smallest $L$ satisfying $\Delta(0, L, \delta/2) \le \varepsilon$, which has a closed form~\cite{abra}, and $L_{i+1}$ to the smallest $L$ satisfying $\Delta(\omega^*_i, L, \delta/2^{i+1}) \le \varepsilon$. Unlike~\cite{abra}, if no such $L$ exists or it exceeds $|\mathcal{V}|$, we set $L_{i+1} = \lceil c\,L_i \rceil$ with a constant $c > 1$. This is necessary because our binary vectors $\mathbf{x}_u$ have discretely varying norms, which inflates $\omega^*$ and can push the required sample size beyond $|\mathcal{V}|$. In practice, this moderate increase suffices. If $L_{i+1}$ still exceeds $|\mathcal{V}|$, we stop sampling and rank all items.

\vspace{-3mm}
\subsection{Batched Fidelity Test}
\label{sec:batched}

The published RSIR implementation~\cite{rsir} tests one synthetic sequence at a time.
Ours tests the $B \times m$ synthetic sequences in each batch \emph{in parallel}, where $B$ is the number of item sequences and $m$ the number of synthetic sequences generated per item sequence; the decisions are unchanged.

Because sequences terminate at different generation steps, a Boolean mask $\mathbf{z} \in \{0,1\}^{Bm}$ tracks which remain active ($\mathbf{z}_b = 1$ if the $b$-th sequence is active).
At each step, only the active sequences are passed through the model, and the ranks are computed with a single tensor operation.
For each batch, we draw a new sample of items and compute the bound in Eq.~\eqref{eq:delta} once.

%% file: sections/05_experiments.tex
\vspace{-2mm}
\input{tables/datasets}
\section{Experiments}
\subsection{Experimental Settings}
\subsubsection{Datasets.}
We use three datasets from Amazon Reviews 2023 (Office, Cellphone, and Sports) and retain only users and items with at least five interactions. Table~\ref{tab:dataset} summarizes the resulting datasets.

\subsubsection{Comparison Methods.}
We use three backbones: SASRec~\cite{SASRec}, CL4SRec~\cite{xie2022cl4srec}, and HSTU~\cite{HSTU}.
For each, we compare \method and \methodexact (\method without rank estimation) against three kinds of data augmentation:
(i) heuristic augmentation of existing sequences (Reordering~\cite{xie2022cl4srec});
(ii) generation with an additional model (DiffuASR~\cite{liu2023diffuasr}); and
(iii) bootstrapping with the recommendation model itself.
The bootstrapping baselines cover three aspects.
Exact ranking: RSIR~\cite{rsir} and PopRank rank items directly from model scores; PopRank generates only the 10\% most frequent items.
Rank estimation: Cluster~\cite{rsir}, Hoeffding~\cite{hoeffding}, and Rademacher~\cite{bartlett2002rademacher} estimate ranks from a subset of $\mathcal{V}$ to reduce the fidelity-test cost; Cluster groups items into 100 clusters via $k$-means on the item embeddings and ranks only the 10 clusters closest to the context sequence.
Score adjustment: MMR~\cite{carbonell1998use} promotes diversity by lowering the scores of items similar to those in the context sequence: $\tilde{y}_v = 0.7 \cdot \hat{y}_v - 0.3 \cdot \max_{u \in S_{\mathrm{ctx}}} \cos(\mathbf{e}_v, \mathbf{e}_u)$. PopPen favors less popular items via $\tilde{y}_v = \hat{y}_v - 10 / r_k(v)$, where $r_k(v)$ is the frequency rank of $v$ in the training data at iteration $k$.

\vspace{-3mm}
\subsubsection{Implementation Details.}
We follow the leave-one-out protocol, holding out the last and second-to-last items of each sequence for testing and validation, and report Recall@20 and NDCG@20.
Backbones are trained with Adam (embedding size 64, dropout 0.5, batch size 256, learning rate 0.001) for up to 1000 epochs with early-stopping patience 20.
For generation, we set $\tau = 20$, $m = 5$, $\rho = 0.5$, and $\lambda = 2$, and apply add-one smoothing to item counts since unseen items have a zero reference share.
For \method and Hoeffding, we set $\varepsilon = 0.025$ and $\delta = 0.05$, with $c = 1.5$ for \method.
Reordering and DiffuASR follow the RSIR code~\cite{rsir} and the official implementation~\cite{liu2023diffuasr}, respectively.

\input{tables/performance_eval}

\subsection{Recommendation Performance Analysis}
\label{sec:overall}

Table~\ref{tab:performance_eval} shows that \methodexact consistently outperforms RSIR, and both \method and \methodexact outperform the backbone in almost all settings. Cost-reduction methods (Cluster, Hoeffding, and Rademacher) generally perform worse than RSIR, indicating an efficiency–quality trade-off. MMR and PopPen also perform worse than \methodexact. In particular, PopPen---which only penalizes popular items---yields little or no gain over the RSIR, underscoring the need for distribution-aware adjustment.

\begin{figure}[h]
  \centering
  \includegraphics[width=0.88\textwidth]{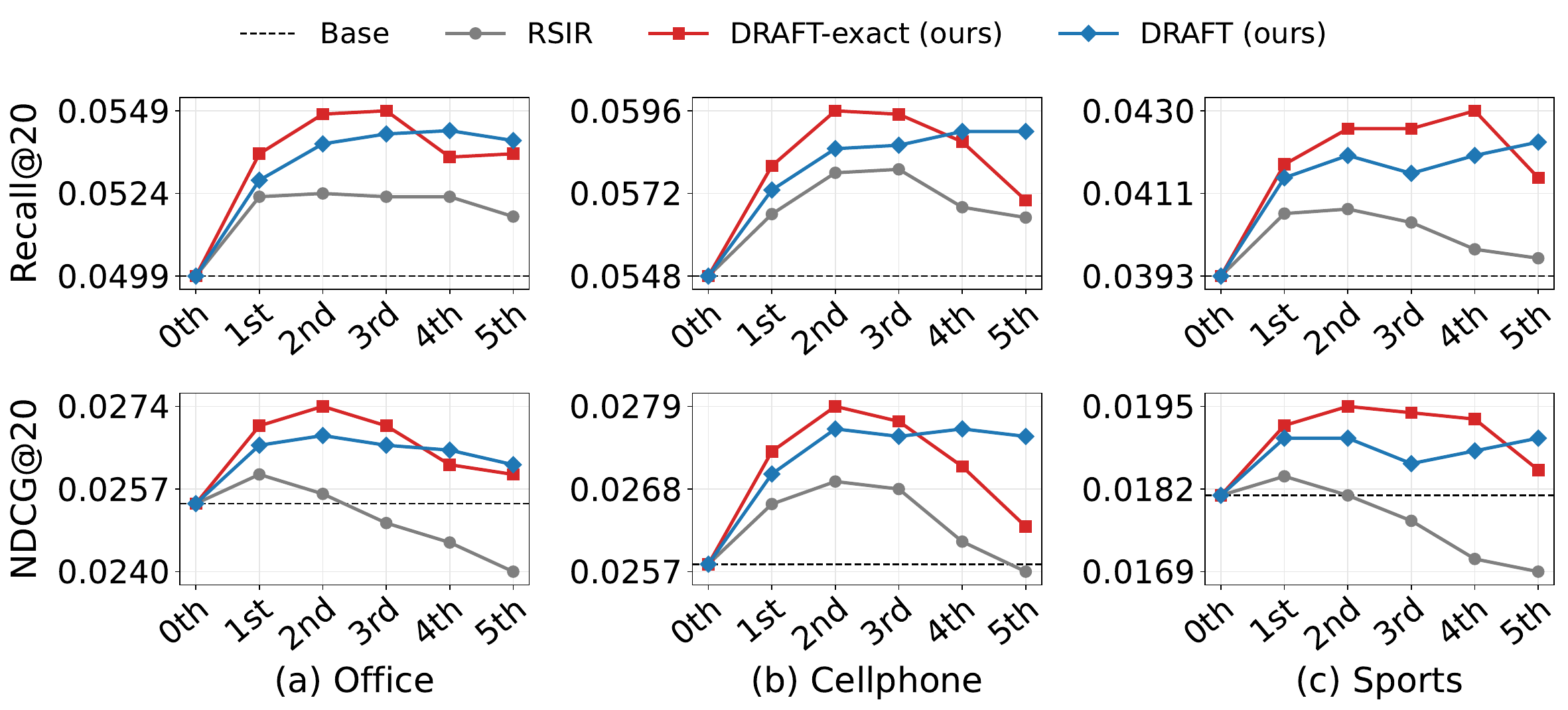}
  \caption{Recall@20 and NDCG@20 of RSIR, \methodexact, and \method across five recursive iterations. The dashed line represents the performance of SASRec.}
  \label{fig:ri_eval}
  \vspace{-3mm}
\end{figure}

\begin{figure}[h]
  \centering
  \includegraphics[width=0.87\textwidth]{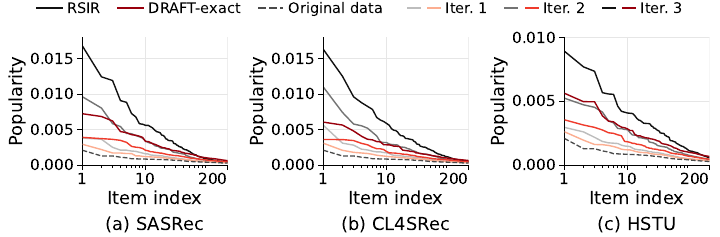}
  \caption{Popularity of the top 200 items in the training data over recursive iterations on Office across various backbone models SASRec, CL4SRec, and HSTU.}
  \label{fig:effectiveness}
  \vspace{-3mm}
\end{figure}

With SASRec as the backbone, RSIR first improves over five iterations but then declines, eventually falling below SASRec in NDCG@20 on all datasets (Fig.~\ref{fig:ri_eval}). In contrast, \methodexact consistently stays above RSIR.
Figure~\ref{fig:effectiveness} illustrates this: RSIR rapidly concentrates interactions on popular items, while \methodexact significantly reduces this concentration.
Thus, accounting for the item distribution prevents performance degradation across recursive iterations.

\begin{figure}[tb]
  \centering
  \includegraphics[width=0.87\linewidth]{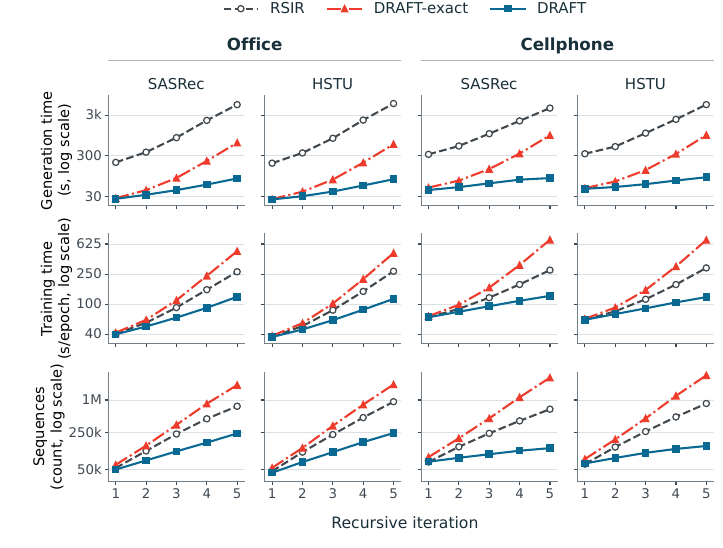}
  \caption{Generation time, training time per epoch, and synthetic sequence count over recursive iterations. Each row uses a shared logarithmic y-axis across datasets and backbones. Lines end at the last measured iteration.}
  \label{fig:runtime-growth}
  \vspace{-2mm}
\end{figure}

\subsection{Runtime and Synthetic Data Size Comparisons}  
We measure generation time and training time per epoch (Fig.~\ref{fig:runtime-growth}).
\methodexact generates sequences faster than RSIR at every iteration in all settings, even though it produces more sequences, owing to its batched fidelity test; sampling in \method reduces this cost further.
At iteration~5 on Office (SASRec), \method and \methodexact are about 66$\times$ and 9$\times$ faster than RSIR, respectively.
However, because \methodexact produces the most sequences, its training time per epoch grows the fastest.
In contrast, from iteration~2 onward, \method generates the fewest sequences and has the shortest training time per epoch in all settings, as reusing the sampled ranking limits the items available to extend each sequence.
On Cellphone (SASRec) at iteration~5, for example, \method generates 127k sequences, compared with 674k for RSIR and 2.61M for \methodexact. 
HSTU shows the same trends, so the gains do not depend on the backbone.

\subsection{Sampling Accuracy: Rademacher vs. Hoeffding} 

\begin{figure}[!t]
  \centering
  \includegraphics[width=\textwidth]{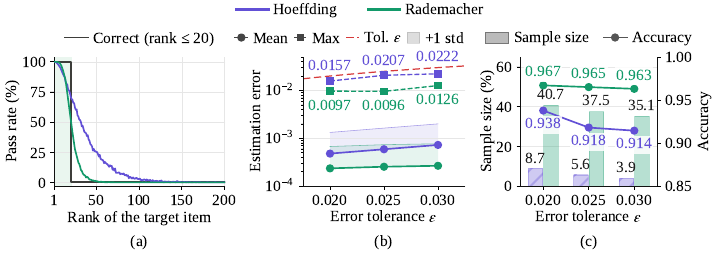}
  \caption{Hoeffding vs.\ Rademacher for the fidelity test on Sports. In (c), accuracy is the share of sampled test results (pass or fail) that match the exact test.}
  \label{fig:estimation_accuracy}
  \vspace{-5mm}
\end{figure}

Figure~\ref{fig:estimation_accuracy}(a) plots fidelity-test pass rates against the target item's actual rank. Rademacher tracks the ideal curve (solid black line) much more closely than Hoeffding, especially beyond rank $\tau$. In (b), both the mean and maximum estimation errors of the two methods remain below the error tolerance $\varepsilon$, with Rademacher consistently achieving lower errors. In (c), although Hoeffding samples fewer items, its sampled fidelity test agrees less often with the exact fidelity test, resulting in lower accuracy. These trends hold for all tolerance settings.

\vspace{-3mm}
\subsection{Ablation Study}
\input{tables/ablation}
In our ablation study (Table \ref{tab:ablation}), batching greatly reduces generation time, and the incremental schedule reduces it further. The Hoeffding bound is a practical option because of its speed, although it reduces accuracy.

%% file: tables/datasets.tex
\begin{wraptable}[6]{r}{0.54\linewidth}
\centering
\small
\vspace{-\intextsep}
\setlength{\abovecaptionskip}{0pt}
\setlength{\belowcaptionskip}{4pt}
\setlength{\tabcolsep}{2pt}
\caption{Dataset statistics.}
\label{tab:dataset}
\begin{tabular}{@{}lrrr@{}}
\hline\hline
 & Office & Cellphone & Sports \\
\hline
\# Users & 223,308 & 380,999 & 409,772 \\
\# Items & 77,551 & 111,480 & 156,235 \\
\# Interactions & 1,800,878 & 2,752,785 & 3,472,020 \\
Avg. length & 8.06 & 7.23 & 8.47 \\
Sparsity & 99.990\% & 99.994\% & 99.995\% \\
\hline\hline
\end{tabular}
\end{wraptable}

%% file: tables/performance_eval.tex
\begin{table}[ht]
\centering
\caption{NDCG@20 (N@20) and Recall@20 (R@20) at the best of three recursive iterations on three datasets with three backbones. Best in \textbf{bold}, second best \underline{underlined}.}
\label{tab:performance_eval}
\footnotesize
\setlength{\tabcolsep}{3pt}
\resizebox{\textwidth}{!}{%
\begin{tabular}{ccccccccccccccc}
\hline\hline
\rotatebox{65}{Backbone} & Dataset & Metric & Base & \rotatebox{65}{+Reordering} & \rotatebox{65}{+DiffuASR} & \rotatebox{65}{+RSIR} & \rotatebox{65}{+Cluster} & \rotatebox{65}{+PopRank} & \rotatebox{65}{+Hoeffding} & \rotatebox{65}{+Rademacher} & \rotatebox{65}{+MMR} & \rotatebox{65}{+PopPen} & \rotatebox{65}{+\methodexact} & \rotatebox{65}{+\method} \\ \hline
\multirow{6}{*}{\rotatebox[origin=c]{65}{SASRec}}
& \multirow{2}{*}{Office} & N@20 & 0.0254 & 0.0266 & 0.0258 & 0.0260 & 0.0258 & 0.0261 & 0.0258 & 0.0259 & 0.0256 & 0.0261 & \textbf{0.0274} & \underline{0.0268} \\
& & R@20 & 0.0499 & 0.0523 & 0.0506 & 0.0523 & 0.0521 & 0.0513 & 0.0515 & 0.0517 & 0.0517 & 0.0526 & \textbf{0.0548} & \underline{0.0539} \\ \cline{2-15}
& \multirow{2}{*}{Cellphone} & N@20 & 0.0258 & 0.0270 & 0.0256 & 0.0269 & 0.0271 & 0.0260 & 0.0266 & 0.0266 & 0.0267 & 0.0267 & \textbf{0.0279} & \underline{0.0276} \\
& & R@20 & 0.0548 & 0.0573 & 0.0548 & 0.0578 & 0.0583 & 0.0555 & 0.0568 & 0.0571 & 0.0575 & 0.0570 & \textbf{0.0596} & \underline{0.0585} \\ \cline{2-15}
& \multirow{2}{*}{Sports} & N@20 & 0.0181 & 0.0186 & 0.0181 & 0.0184 & 0.0183 & 0.0186 & 0.0185 & 0.0185 & 0.0184 & 0.0183 & \textbf{0.0195} & \underline{0.0190} \\
& & R@20 & 0.0393 & 0.0406 & 0.0393 & 0.0407 & 0.0406 & 0.0400 & 0.0405 & 0.0406 & 0.0409 & 0.0406 & \textbf{0.0426} & \underline{0.0420} \\ \hline
\multirow{6}{*}{\rotatebox[origin=c]{65}{CL4SRec}}
& \multirow{2}{*}{Office} & N@20 & 0.0268 & 0.0268 & 0.0264 & 0.0265 & 0.0267 & 0.0266 & 0.0268 & 0.0265 & 0.0267 & 0.0267 & \textbf{0.0272} & \underline{0.0269} \\
& & R@20 & 0.0516 & 0.0520 & 0.0510 & 0.0524 & 0.0521 & 0.0513 & 0.0522 & 0.0520 & 0.0522 & 0.0524 & \textbf{0.0538} & \underline{0.0531} \\ \cline{2-15}
& \multirow{2}{*}{Cellphone} & N@20 & 0.0270 & 0.0273 & 0.0271 & 0.0276 & \underline{0.0278} & 0.0271 & 0.0275 & \underline{0.0278} & 0.0276 & \underline{0.0278} & \textbf{0.0281} & \underline{0.0278} \\
& & R@20 & 0.0565 & 0.0575 & 0.0568 & 0.0582 & 0.0587 & 0.0570 & 0.0579 & 0.0588 & 0.0583 & 0.0585 & \underline{0.0591} & \textbf{0.0593} \\ \cline{2-15}
& \multirow{2}{*}{Sports} & N@20 & 0.0191 & 0.0194 & 0.0189 & 0.0193 & 0.0193 & 0.0194 & 0.0193 & 0.0192 & 0.0191 & 0.0190 & \textbf{0.0200} & \underline{0.0196} \\
& & R@20 & 0.0408 & 0.0414 & 0.0404 & 0.0415 & 0.0415 & 0.0412 & 0.0414 & 0.0419 & 0.0411 & 0.0416 & \textbf{0.0433} & \underline{0.0424} \\ \hline
\multirow{6}{*}{\rotatebox[origin=c]{65}{HSTU}}
& \multirow{2}{*}{Office} & N@20 & 0.0250 & 0.0253 & 0.0253 & 0.0262 & 0.0260 & 0.0253 & 0.0259 & 0.0256 & 0.0257 & 0.0263 & \textbf{0.0276} & \underline{0.0266} \\
& & R@20 & 0.0503 & 0.0514 & 0.0506 & 0.0536 & \underline{0.0551} & 0.0508 & 0.0540 & 0.0543 & 0.0539 & 0.0543 & \textbf{0.0565} & 0.0548 \\ \cline{2-15}
& \multirow{2}{*}{Cellphone} & N@20 & 0.0248 & 0.0250 & 0.0247 & 0.0270 & 0.0272 & 0.0254 & 0.0263 & 0.0268 & 0.0269 & 0.0267 & \textbf{0.0283} & \underline{0.0274} \\
& & R@20 & 0.0530 & 0.0538 & 0.0533 & 0.0588 & 0.0593 & 0.0540 & 0.0565 & 0.0577 & 0.0586 & 0.0589 & \textbf{0.0611} & \underline{0.0594} \\ \cline{2-15}
& \multirow{2}{*}{Sports} & N@20 & 0.0164 & 0.0164 & 0.0163 & 0.0177 & 0.0174 & 0.0170 & 0.0173 & 0.0175 & 0.0176 & 0.0175 & \textbf{0.0187} & \underline{0.0183} \\
& & R@20 & 0.0364 & 0.0371 & 0.0361 & 0.0397 & 0.0395 & 0.0374 & 0.0393 & 0.0391 & 0.0394 & 0.0395 & \textbf{0.0424} & \underline{0.0412} \\ \hline\hline
\end{tabular}%
}
\end{table}

%% file: tables/ablation.tex
\begin{wraptable}[6]{r}{0.35\linewidth}
\centering
\small
\vspace{-\intextsep}
\setlength{\abovecaptionskip}{0pt}
\setlength{\belowcaptionskip}{0pt}
\caption{DRAFT ablation on Sports with SASRec.}
\label{tab:ablation}
\setlength{\tabcolsep}{2pt}
\begin{tabular*}{\linewidth}{@{\extracolsep{\fill}}lr@{}}
\hline
Method & Time (s)  \\ \hline
\method & 58.34  \\
\quad w/o inc. schedule & 71.26 \\
\quad w/o batching & 425.40  \\
\quad w Hoeffding & 27.67 \\ \hline
\end{tabular*}
\end{wraptable}

%% file: sections/06_conclusion.tex
\section{Conclusion} 
We addressed two issues in recursive synthetic-sequence generation for sequential recommendation: popularity concentration and computational cost. In experiments, \methodexact improves recommendation performance, while \method effectively reduces runtime.
Future work includes a dynamic item score adjustment that evolves toward an ultimate item distribution, using recommendation performance as a feedback signal.